\documentclass[12pt]{article}
\usepackage[utf8]{inputenc}
\usepackage[T1]{fontenc}
\usepackage{lmodern}
\usepackage{amsmath,amssymb,amsthm}
\usepackage[authoryear,round]{natbib}
\usepackage[colorlinks=true,citecolor=blue,linkcolor=blue,urlcolor=blue]{hyperref}
\usepackage[margin=25mm]{geometry}
\usepackage{setspace}
\newtheorem{theorem}{Theorem}

\newtheorem{proposition}{Proposition}
\newtheorem{corollary}{Corollary}
\theoremstyle{definition}

\newtheorem{example}{Example}
\newtheorem{remark}{Remark}
\newcommand{\R}{\mathbb R}
\newcommand{\W}{\mathcal W}

\title{Ordinal and Cardinal Single Crossing:\\ Monotone Choice, Screening, and Bayesian Games}
\author{Jaime Orrillo\thanks{Catholic University of Bras\'ilia. E-mail: \texttt{orrillo@p.ucb.br}, \texttt{jjoc@impa.br}.}}
\date{December 2026}

\begin{document}
\maketitle

\begin{abstract}
Strictly increasing likelihood ratios of a kernel characterize strict single crossing of integrals of single-crossing functions, and a strictly increasing score characterizes a positive derivative at the crossing. This paper shows that the first condition is ordinal, invariant under every increasing reparametrization of the parameter, while the second is cardinal, and that some failures of the second are intrinsic, surviving every differentiable reparametrization. We trace the distinction through three applications. In decision problems, likelihood ratios characterize monotonicity of every optimal choice, while the score governs the derivative of the optimal choice. In screening, they characterize the ordinal Spence--Mirrlees condition, which suffices for global incentive compatibility. In Bayesian games, they characterize monotone best responses, the single crossing condition of Athey (2001) in strong form, while the score governs the slope of best-response cutoffs.
\end{abstract}



\newpage

\section{Introduction}

Monotone comparative statics under uncertainty, incentive compatibility in screening, and the existence of monotone equilibria in Bayesian games all rest on the same operation: integrating a function that changes sign at most once against a positive kernel indexed by a parameter, and asking how the sign pattern survives. In \citet{Orrillo2026} we showed that two conclusions usually drawn together from log-supermodularity of the kernel have different characterizations. Strict single crossing of the integral, for every admissible integrand, holds exactly when every likelihood ratio of the kernel is strictly increasing. A strictly positive derivative of the integral where it vanishes, which we called transversality, holds exactly when the score of the kernel, the derivative of its logarithm with respect to the parameter, is strictly increasing in the state. The gap between the two consists of crossings with zero derivative. That paper applied the distinction to the security-bid auctions of \citet{DeMarzoKremerSkrzypacz2005} and \citet{Yuan2026}.

This paper studies what the distinction means in general and where it matters. The first result explains it. The likelihood ratio condition is ordinal: it is invariant under every increasing reparametrization of the parameter. The score condition is cardinal: it is preserved by reparametrizations with positive derivative and destroyed wherever the derivative of the reparametrization vanishes (Proposition~\ref{prop:ordinal}). Some failures of transversality are therefore artefacts of how the parameter is measured; others are not, and in the auction density of \citet{Orrillo2026} the failure persists under every reparametrization that keeps the density differentiable (Proposition~\ref{prop:intrinsic}). These two results are the main contribution of the paper: they turn the gap between likelihood ratios and scores from a technical remainder into a distinction between what the information structure determines and what depends on how the parameter is measured.

The applications map the scope of that distinction. Their content is necessity: in decision problems, screening and Bayesian games, likelihood ratios are not only sufficient for the ordinal conclusion but nothing weaker suffices, and the witness is always a simple problem, binary or linear in the action, built from the integrand that the characterization of \citet{Orrillo2026} produces.

They follow one pattern: likelihood ratios deliver, and are necessary for, the ordinal conclusion; the score is needed for the corresponding derivative conclusion. For a decision maker whose payoff increments cross once in the state, strictly increasing likelihood ratios are necessary and sufficient for every optimal choice, not only some selection, to be non-decreasing in the signal; with a concave payoff they make the optimal action strictly increasing, but its derivative is positive exactly where the score is strictly increasing (Propositions~\ref{prop:monsel} and~\ref{prop:smooth}). In screening, likelihood ratios are necessary and sufficient for the Spence--Mirrlees condition in ordinal form, which suffices to pass from the first-order condition to global incentive compatibility, while the strict cardinal form requires the score (Propositions~\ref{prop:sm} and~\ref{prop:ic}). In Bayesian games in which types affect payoffs through beliefs, likelihood ratios are necessary and sufficient for every best response to a non-decreasing strategy to be non-decreasing, the single crossing condition of \citet{Athey2001} in strong form; in coordination games they make best-response cutoffs well defined and monotone, but the cutoff map is differentiable exactly where the score delivers transversality (Propositions~\ref{prop:mbr} and~\ref{prop:cutoff}).

Preservation of sign patterns by totally positive kernels is the variation-diminishing property of \citet{Karlin1968}, and its use in economics under uncertainty is systematized by \citet{Athey2002}. Monotone comparative statics rest on single crossing of incremental differences \citep{MilgromShannon1994,QuahStrulovici2009}, and single crossing is not preserved by sums in general \citep{QuahStrulovici2012}. \citet{KartikLeeRappoport2024} characterize the utility functions whose expectations have single-crossing differences across all distributions in a convex environment; here the integrand is fixed and the kernel is characterized. The Spence--Mirrlees condition goes back to \citet{Spence1973} and \citet{Mirrlees1971}, and existence of monotone equilibria under a single crossing condition to \citet{Athey2001}.

\section{Preliminaries}\label{sec:prelim}

Let $A\subseteq\R$ and $B\subseteq\R$ be intervals with nonempty interior, and $g:A\times B\to(0,\infty)$ continuous. For a bounded measurable $f$ with compact support in $A$, write $H(y)=\int_Af(x)g(x,y)\,dx$. A function $\varphi$ on an interval satisfies \emph{weak single crossing} (WSC) if $\varphi(x)>0$ implies $\varphi(x')\ge0$ for $x'>x$, and \emph{strict single crossing} (SSC) if $\varphi(x)\ge0$ implies $\varphi(x')>0$ for $x'>x$. Let $\W$ be the class of bounded measurable functions $f:A\to\R$ with compact support in $A$ that satisfy WSC and are non-zero on a set of positive measure. For $y_1<y_2$ in $B$, the \emph{likelihood ratio} is $R_{y_1y_2}(x)=g(x,y_2)/g(x,y_1)$; when $g$ is differentiable in $y$, the \emph{score} is $q(x,y)=\partial_y\log g(x,y)$. The following results are proved in \citet{Orrillo2026}.

\begin{theorem}[{\citealp[Theorem~1]{Orrillo2026}}]\label{thm:A}
The following are equivalent: (i) for every $f\in\W$ and $y_1<y_2$ in $B$, $\int_Afg(\cdot,y_1)\ge0$ implies $\int_Afg(\cdot,y_2)>0$; (ii) for every $y_1<y_2$ in $B$, $R_{y_1y_2}$ is strictly increasing on $A$.
\end{theorem}

\begin{remark}[{\citealp[Remark~1]{Orrillo2026}}]\label{rem:integrable}
The implication (ii)$\Rightarrow$(i) of Theorem~\ref{thm:A} holds for every measurable $f$ that satisfies WSC, is non-zero on a set of positive measure, and satisfies $\int_A|f|\,g(\cdot,y)<\infty$ for every $y$; the same applies to (ii)$\Rightarrow$(i) of Theorem~\ref{thm:B}, when differentiation under the integral sign is permitted.
\end{remark}

\begin{theorem}[{\citealp[Theorem~2]{Orrillo2026}}]\label{thm:B}
Fix $y\in B$. Suppose $g$ is continuously differentiable in $y$, $q(\cdot,y)$ is continuous on $A$, and differentiation under the integral sign is permitted for $f\in\W$. The following are equivalent: (i) for every $f\in\W$, $H(y)=0$ implies $H'(y)>0$; (ii) $x\mapsto q(x,y)$ is strictly increasing on $A$.
\end{theorem}

\begin{corollary}[{\citealp[Proposition~1 and Corollary~1]{Orrillo2026}}]\label{cor:weak}
Under the regularity of Theorem~\ref{thm:B} for all $y$, if every $R_{y_1y_2}$ is strictly increasing, then $q(\cdot,y)$ is non-decreasing for every $y$, and for every $f\in\W$, $H(y)=0$ implies $H'(y)\ge0$.
\end{corollary}

\begin{theorem}[{\citealp[Theorem~3]{Orrillo2026}}]\label{thm:index}
Let $H$ be continuous on an open interval. Then $H$ satisfies SSC if and only if $H$ has at most one zero and, if it has one, $H$ is negative to its left and positive to its right.
\end{theorem}

\begin{example}[{\citealp[Example~1]{Orrillo2026}}]\label{ex:sep}
Let $A=[0,2]$ and $g(x,y)=e^{xy^3}$. Every likelihood ratio is strictly increasing, since $\log R_{y_1y_2}(x)=x(y_2^3-y_1^3)$, but the score $q(x,y)=3xy^2$ vanishes identically at $y=0$. For $f=-\mathbf 1_{[0,1]}+\mathbf 1_{(1,2]}$, $H(0)=H'(0)=0$ and $H$ changes sign from negative to positive at $0$.
\end{example}

\section{Ordinal and cardinal conditions}\label{sec:ordinal}

Both conditions are unaffected by a positive factor that depends only on the parameter. If $c:B\to(0,\infty)$ and $\tilde g(x,y)=c(y)\,g(x,y)$, the likelihood ratios of $\tilde g$ are those of $g$ multiplied by $c(y_2)/c(y_1)$, which does not depend on $x$; and when $c$ is differentiable, the score of $\tilde g$ is that of $g$ plus $(\log c)'(y)$, which does not depend on $x$ either. In particular, the two conditions can be checked on an unnormalized kernel or on the conditional density obtained by normalizing it. They behave differently, however, when the parameter itself is measured differently.

\begin{proposition}\label{prop:ordinal}
Let $B'$ be an interval, $\tau:B'\to B$ an increasing homeomorphism, and $g^\tau(x,u)=g(x,\tau(u))$.
\begin{enumerate}
\item[(a)] $g^\tau$ satisfies condition (ii) of Theorem~\ref{thm:A} if and only if $g$ does.
\item[(b)] Suppose $\tau$ is continuously differentiable and $g$ is continuously differentiable in $y$. Then the score of $g^\tau$ is $q^\tau(x,u)=\tau'(u)\,q(x,\tau(u))$. Hence, if $\tau'(u)>0$, condition (ii) of Theorem~\ref{thm:B} holds for $g^\tau$ at $u$ if and only if it holds for $g$ at $\tau(u)$; and if $\tau'(u_0)=0$, then $q^\tau(\cdot,u_0)\equiv0$, and condition (ii) of Theorem~\ref{thm:B} fails for $g^\tau$ at $u_0$.
\item[(c)] Consequently, if $g$ is continuously differentiable in $y$ and satisfies condition (ii) of Theorem~\ref{thm:A}, then for every $y_0$ in the interior of $B$, the kernel $g(x,y_0+u^3)$, defined for $u$ in a neighbourhood of $0$, satisfies condition (ii) of Theorem~\ref{thm:A} and violates condition (ii) of Theorem~\ref{thm:B} at $u=0$.
\end{enumerate}
\end{proposition}

\begin{proof}
(a) For $u_1<u_2$ in $B'$, the likelihood ratio of $g^\tau$ is $R_{\tau(u_1)\tau(u_2)}$, and $\tau(u_1)<\tau(u_2)$; conversely, every pair $y_1<y_2$ in $B$ is of the form $\tau(u_1)<\tau(u_2)$ with $u_1<u_2$. (b) The chain rule. (c) Apply (a) and (b) with $\tau(u)=y_0+u^3$, whose derivative vanishes at $0$.
\end{proof}

Strict single crossing is thus a property of the order of the parameter, while transversality also depends on how the parameter is measured. Example~\ref{ex:sep} is of this kind: $e^{xy^3}=e^{xu}$ with $u=y^3$, and in the parameter $u$ the score $x$ is strictly increasing. One may ask whether every failure of transversality under strictly increasing likelihood ratios is an artefact of the parametrization, removable by measuring the parameter differently. It is not: in the density of \citet[Example~2]{Orrillo2026}, which satisfies all the assumptions of the security-bid auction model of \citet{DeMarzoKremerSkrzypacz2005}, the failure persists under every increasing reparametrization that keeps the density differentiable in the parameter (Proposition~\ref{prop:intrinsic}).

Recall the density of \citet[Example~2]{Orrillo2026}. Let $\gamma(s)=s^3/(1+s^3)$ for $s>0$ and $\gamma(s)=0$ for $s\le0$, $\phi(z)=\gamma(z-3)-\gamma(1-z)$ and $\psi(z)=\arctan z$, and for $t\in[-1,1]$ let
\begin{equation}\label{eq:h0}
h_0(z|t)=\frac{1}{N(t)}\exp\!\big(-z+t\,\phi(z)+t^3\psi(z)\big),\qquad z\ge0,
\end{equation}
where $N(t)$ normalizes. Its likelihood ratios are strictly increasing, $\phi\equiv0$ on $[1,3]$, $\phi>0$ on $(3,\infty)$, and $\psi$ is strictly increasing. At $t=0$ the score $\phi(z)-E_0[\phi(Z)]$ is constant on $[1,3]$, which is how Lemma~5 of \citet{DeMarzoKremerSkrzypacz2005} fails for this density, after the normalization of the signal used there \citep[Section~6.2]{Orrillo2026}. The failure is not an artefact of the parametrization.

\begin{proposition}\label{prop:intrinsic}
Let $h_0$ be the density \eqref{eq:h0} and let $\sigma$ be an increasing homeomorphism from an open interval containing $0$ onto an open subinterval of $(-1,1)$ containing $0$, with $\sigma(0)=0$. If, for every $z\ge0$, the function $u\mapsto\log h_0(z|\sigma(u))$ is differentiable at $u=0$, then its derivative at $u=0$ does not depend on $z$ for $z\in[1,3]$. In particular, the score of the reparametrized density is not strictly increasing at $u=0$.
\end{proposition}

\begin{proof}
Let $\ell(z,t)=\log h_0(z|t)-\log h_0(z|0)=t\,\phi(z)+t^3\psi(z)-\log N(t)+\log N(0)$, and let $d(z)$ be the limit of $\ell(z,\sigma(u))/u$ as $u\to0$, which exists by hypothesis. For $1\le z_1<z_2\le3$, $\phi(z_1)=\phi(z_2)=0$, so
\[
\frac{\ell(z_2,\sigma(u))-\ell(z_1,\sigma(u))}{u}=\frac{\sigma(u)^3}{u}\big(\psi(z_2)-\psi(z_1)\big),
\]
and since $\psi(z_2)>\psi(z_1)$, the limit $k=\lim_{u\to0}\sigma(u)^3/u$ exists and is finite. Take $z_3>3$, so that $\phi(z_3)>0$. Then
\[
\frac{\ell(z_3,\sigma(u))-\ell(z_1,\sigma(u))}{u}=\frac{\sigma(u)}{u}\,\phi(z_3)+\frac{\sigma(u)^3}{u}\big(\psi(z_3)-\psi(z_1)\big)
\]
converges, so $\sigma(u)/u$ converges to a finite limit. Hence $\sigma(u)^3/u=(\sigma(u)/u)^3u^2\to0$, so $k=0$ and $d(z_2)=d(z_1)$.
\end{proof}

\section{Monotone responses}\label{sec:responses}

A decision maker observes a signal $y\in B$ and chooses an action $a$ from a set $\mathcal A\subseteq\R$. The state $x\in A$ has conditional density $p(x|y)$, continuous and positive on $A\times B$. The payoff is $u(a,x)$, measurable in $x$, with $\int_A|u(a,x)|\,p(x|y)\,dx<\infty$ for all $a$ and $y$, and the expected payoff is
\[
U(a,y)=\int_A u(a,x)\,p(x|y)\,dx .
\]
Let $X^*(y)=\arg\max_{a\in\mathcal A}U(a,y)$. The payoff has \emph{single-crossing increments} if, for all $a<a'$ in $\mathcal A$, the increment $x\mapsto u(a',x)-u(a,x)$ satisfies WSC and is non-zero on a set of positive measure. This is the setting of \citet{Athey2002}, who shows that weak log-supermodularity of $p$ yields monotone comparative statics in the strong set order, so that some selection from $X^*$ is non-decreasing. The strict condition gives more, and is exactly what is needed.

\begin{proposition}[Monotone selections]\label{prop:monsel}
The following are equivalent:
\begin{enumerate}
\item[(i)] for every $y_1<y_2$ in $B$, the likelihood ratio $p(\cdot|y_2)/p(\cdot|y_1)$ is strictly increasing on $A$;
\item[(ii)] for every action set $\mathcal A$ and every payoff $u$ with single-crossing increments, if $y_1<y_2$, $a_1\in X^*(y_1)$ and $a_2\in X^*(y_2)$, then $a_1\le a_2$.
\end{enumerate}
\end{proposition}

\begin{proof}
(i)$\Rightarrow$(ii). Suppose $a_2<a_1$. The increment $f=u(a_1,\cdot)-u(a_2,\cdot)$ satisfies WSC, is non-zero on a set of positive measure, and is integrable against $p(\cdot|y)$ for every $y$. Since $a_1\in X^*(y_1)$, $\int_Af\,p(\cdot|y_1)=U(a_1,y_1)-U(a_2,y_1)\ge0$. By Theorem~\ref{thm:A} and Remark~\ref{rem:integrable}, $U(a_1,y_2)-U(a_2,y_2)=\int_Af\,p(\cdot|y_2)>0$, which contradicts $a_2\in X^*(y_2)$.

(ii)$\Rightarrow$(i). If (i) fails, Theorem~\ref{thm:A}, applied with $g=p$, gives $f\in\W$ and $y_1<y_2$ with $\int_Af\,p(\cdot|y_1)\ge0$ and $\int_Af\,p(\cdot|y_2)\le0$. Let $\mathcal A=\{0,1\}$, $u(0,x)=0$ and $u(1,x)=f(x)$. The single increment $f$ satisfies WSC and is non-zero on a set of positive measure, and it is bounded. Then $U(1,y_1)\ge U(0,y_1)$, so $1\in X^*(y_1)$, and $U(1,y_2)\le U(0,y_2)$, so $0\in X^*(y_2)$, which contradicts (ii).
\end{proof}

The necessity in Proposition~\ref{prop:monsel} is universal: no weaker condition on the information structure delivers monotone selections for every payoff with single-crossing increments, and the binary-action problem in the proof is the witness. It does not say that a particular decision problem, with a fixed payoff, requires the condition. The same applies to the necessity parts of Propositions~\ref{prop:smooth} and \ref{prop:sm} below.

When actions form an interval and the payoff is smooth and concave, the question is whether the optimal action increases strictly, and whether it does so with a positive derivative. Assume now that $\mathcal A$ is an open interval; that $u(\cdot,x)$ is twice continuously differentiable; that $\int_A|u_a(a,x)|\,p(x|y)\,dx<\infty$ for all $a$ and $y$; that differentiation under the integral sign, in $a$ and in $y$, is permitted for the functions below; and that for each $y$ the function $U(\cdot,y)$ is strictly concave with a maximizer $a^*(y)$ in $\mathcal A$, so that $U_a(a^*(y),y)=0$. We say that \emph{marginal utility crosses once at the optimum} at $y$ if $x\mapsto u_a(a^*(y),x)$ satisfies WSC and is non-zero on a set of positive measure.

\begin{proposition}[Strict and smooth responses]\label{prop:smooth}
\begin{enumerate}
\item[(a)] If condition (i) of Proposition~\ref{prop:monsel} holds and marginal utility crosses once at the optimum at every $y$, then $a^*$ is strictly increasing on $B$.
\item[(b)] Suppose $p$ satisfies the regularity of Theorem~\ref{thm:B} at every $y\in B$, with score $q(x,y)=\partial_y\log p(x|y)$; that $U_a$ is continuously differentiable on a neighbourhood of $(a^*(y),y)$, with $U_{aa}(a^*(y),y)<0$; and that marginal utility crosses once at the optimum at $y$. Then $a^*$ is differentiable at $y$ and
\[
a^{*\prime}(y)=\frac{\int_A u_a(a^*(y),x)\,q(x,y)\,p(x|y)\,dx}{-U_{aa}(a^*(y),y)} .
\]
If $q(\cdot,y)$ is strictly increasing, then $a^{*\prime}(y)>0$. If only condition (i) of Proposition~\ref{prop:monsel} holds, then $a^{*\prime}(y)\ge0$.
\item[(c)] Suppose $p$ satisfies the regularity of Theorem~\ref{thm:B} at every $y\in B$. If $q(\cdot,y_0)$ is not strictly increasing, there is a payoff satisfying the hypotheses of (b) at $y_0$ with $a^{*\prime}(y_0)\le0$; if, moreover, condition (i) of Proposition~\ref{prop:monsel} holds, then $a^{*\prime}(y_0)=0$.
\end{enumerate}
\end{proposition}

\begin{proof}
(a) Let $y_1<y_2$ and $f=u_a(a^*(y_1),\cdot)$. Then $\int_Af\,p(\cdot|y_1)=U_a(a^*(y_1),y_1)=0$, so by Theorem~\ref{thm:A} and Remark~\ref{rem:integrable}, $U_a(a^*(y_1),y_2)=\int_Af\,p(\cdot|y_2)>0$. Since $U(\cdot,y_2)$ is strictly concave, $U_a(\cdot,y_2)$ is strictly decreasing, and $U_a(a^*(y_2),y_2)=0$ gives $a^*(y_2)>a^*(y_1)$.

(b) The implicit function theorem applied to $U_a(a,y)=0$ on that neighbourhood gives differentiability and $a^{*\prime}(y)=-U_{ay}(a^*(y),y)/U_{aa}(a^*(y),y)$, and $U_{ay}(a^*(y),y)=\int_Au_a(a^*(y),x)\,q(x,y)\,p(x|y)\,dx$. With $f=u_a(a^*(y),\cdot)$ and $H(t)=\int_Af\,p(\cdot|t)$, this numerator is $H'(y)$, and $H(y)=0$. If $q(\cdot,y)$ is strictly increasing, $H'(y)>0$ by the argument of Theorem~\ref{thm:B}, (ii)$\Rightarrow$(i), with Remark~\ref{rem:integrable}. Under condition (i) of Proposition~\ref{prop:monsel}, $H'(y)\ge0$ by Corollary~\ref{cor:weak} and Remark~\ref{rem:integrable}.

(c) Theorem~\ref{thm:B}, applied with $g=p$, gives $f\in\W$ with $\int_Af\,p(\cdot|y_0)=0$ and $\frac{d}{dy}\int_Af\,p(\cdot|y)\big|_{y_0}\le0$. Since $f$ is bounded with compact support and $\partial_yp$ is continuous, $H(y)=\int_Af\,p(\cdot|y)$ is continuously differentiable. Let $\mathcal A=\R$ and $u(a,x)=a f(x)-a^2/2$. Then $U(a,y)=aH(y)-a^2/2$, so $U$ is strictly concave in $a$, $a^*(y)=H(y)$, $U_{aa}=-1$, and $u_a(a^*(y_0),\cdot)=f-H(y_0)=f$ satisfies WSC and is non-zero on a set of positive measure. Hence $a^{*\prime}(y_0)=H'(y_0)\le0$. Under condition (i) of Proposition~\ref{prop:monsel}, $H'(y_0)\ge0$ by Corollary~\ref{cor:weak}, so $H'(y_0)=0$.
\end{proof}

\begin{example}[A posterior mean with zero derivative]\label{ex:posterior}
Let $A=[0,2]$, $p(x|y)=e^{xy^3}/N(y)$ with $N(y)=\int_0^2e^{xy^3}dx$, and $u(a,x)=a(x-1)-a^2/2$. Then $a^*(y)=E[X|y]-1$, and $u_a(a^*(y),x)=x-1-a^*(y)$ is strictly increasing in $x$, so it crosses once at the optimum at every $y$, and changes sign on $(0,2)$ because $a^*(y)+1=E[X|y]\in(0,2)$. The likelihood ratios are strictly increasing (Example~\ref{ex:sep} and the normalization remark of Section~\ref{sec:ordinal}), so $a^*$ is strictly increasing by Proposition~\ref{prop:smooth}(a). But $a^{*\prime}(y)=3y^2\,\mathrm{Var}(X|y)$, which vanishes at $y=0$.
\end{example}

The distinction matters for how a response is used. An observer who sees the action and wants to recover the signal, as in signalling or social learning, needs only that the response be strictly increasing, which likelihood ratios deliver. Arguments that differentiate the response, as in local comparative statics or in first-order approaches to incentive problems, need its derivative to be positive, which requires the score. In Example~\ref{ex:posterior} the inverse of $a^*$ exists but is not differentiable at $a^*(0)$.

\section{Screening}\label{sec:screening}

An agent privately knows his type $\theta\in\Theta$, an open interval. The outcome $x\in A$ has conditional density $p(x|\theta)$, continuous and positive on $A\times\Theta$. A principal offers contracts from a family indexed by $a\in\mathcal A$, an open interval; contract $a$ gives the agent utility $u(a,x)$ in outcome $x$. Securities, insurance coverage and incentive schemes are of this form. Assume that $u(\cdot,x)$ is continuously differentiable, that $\int_A|u(a,x)|\,p(x|\theta)\,dx$ and $\int_A|u_a(a,x)|\,p(x|\theta)\,dx$ are finite, and that
\[
U(a,\theta)=\int_Au(a,x)\,p(x|\theta)\,dx,\qquad U_a(a,\theta)=\int_Au_a(a,x)\,p(x|\theta)\,dx,
\]
with $U_a$ continuous on $\mathcal A\times\Theta$ and equal to the partial derivative of $U$ with respect to $a$. The payoff has \emph{single-crossing marginal utility} if, for every $a\in\mathcal A$, the function $x\mapsto u_a(a,x)$ satisfies WSC and is non-zero on a set of positive measure.

An allocation $\alpha:\Theta\to\mathcal A$ is \emph{incentive compatible} if $U(\alpha(\theta),\theta)\ge U(\alpha(\theta'),\theta)$ for all $\theta,\theta'$, and satisfies the \emph{first-order condition} if $U_a(\alpha(\theta),\theta)=0$ for every $\theta$. Sufficiency of the first-order condition for incentive compatibility is usually derived from a Spence--Mirrlees condition \citep{Spence1973,Mirrlees1971}, stated as a sign of the cross-partial derivative $U_{a\theta}$. Here the payoff is an integral, and the question is what the information structure delivers.

\begin{proposition}[Spence--Mirrlees from primitives]\label{prop:sm}
\begin{enumerate}
\item[(a)] Condition (i) of Proposition~\ref{prop:monsel} holds for $p$ if and only if, for every payoff with single-crossing marginal utility and every $a\in\mathcal A$, the function $\theta\mapsto U_a(a,\theta)$ satisfies SSC.
\item[(b)] Fix $\theta$ and suppose $p$ satisfies the regularity of Theorem~\ref{thm:B}, with score $q(x,\theta)=\partial_\theta\log p(x|\theta)$. Then $q(\cdot,\theta)$ is strictly increasing if and only if, for every payoff with single-crossing marginal utility for which differentiation of $U_a$ in $\theta$ under the integral sign is permitted, $U_a(a,\theta)=0$ implies $U_{a\theta}(a,\theta)>0$.
\end{enumerate}
\end{proposition}

\begin{proof}
Sufficiency in (a) and (b): apply Theorem~\ref{thm:A}, respectively the argument of Theorem~\ref{thm:B}, (ii)$\Rightarrow$(i), to $f=u_a(a,\cdot)$, with Remark~\ref{rem:integrable}. Necessity: if the condition on $p$ fails, Theorem~\ref{thm:A}, respectively Theorem~\ref{thm:B}, applied with $g=p$, gives a bounded $f\in\W$ with compact support for which the conclusion fails for $H(\theta)=\int_Af\,p(\cdot|\theta)$. Let $u(a,x)=a f(x)$. Then $u_a(a,\cdot)=f$ for every $a$, so the payoff has single-crossing marginal utility, and $U_a(a,\theta)=H(\theta)$ for every $a$.
\end{proof}

Thus likelihood ratios deliver the Spence--Mirrlees condition in ordinal form, single crossing of marginal utility in the type, and nothing more is needed to pass from local to global incentive compatibility. The strict cardinal form, a positive cross-partial derivative where marginal utility vanishes, holds exactly where the score is strictly increasing; away from such points the information structure determines no sign of $U_{a\theta}$.

\begin{proposition}[Local to global incentive compatibility]\label{prop:ic}
Suppose condition (i) of Proposition~\ref{prop:monsel} holds for $p$ and the payoff has single-crossing marginal utility. If $\alpha$ is continuous, non-decreasing, and satisfies the first-order condition, then $\alpha$ is incentive compatible.
\end{proposition}

\begin{proof}
Since $U_a$ is continuous, $U(\cdot,\theta)$ is continuously differentiable. Let $\theta'<\theta$. Then
\[
U(\alpha(\theta),\theta)-U(\alpha(\theta'),\theta)=\int_{\alpha(\theta')}^{\alpha(\theta)}U_a(b,\theta)\,db .
\]
For $b\in[\alpha(\theta'),\alpha(\theta)]$, continuity of $\alpha$ gives $s\in[\theta',\theta]$ with $\alpha(s)=b$, and $U_a(b,s)=0$ by the first-order condition. If $s<\theta$, Proposition~\ref{prop:sm}(a) gives $U_a(b,\theta)>0$; if $s=\theta$, $U_a(b,\theta)=0$. The integrand is non-negative, and so is the difference. Now let $\theta'>\theta$. Then
\[
U(\alpha(\theta),\theta)-U(\alpha(\theta'),\theta)=-\int_{\alpha(\theta)}^{\alpha(\theta')}U_a(b,\theta)\,db .
\]
For $b$ in this interval there is $s\in[\theta,\theta']$ with $\alpha(s)=b$ and $U_a(b,s)=0$. If $s>\theta$, then $U_a(b,\theta)<0$, for otherwise strict single crossing would give $U_a(b,s)>0$; if $s=\theta$, $U_a(b,\theta)=0$. The integrand is non-positive, and the difference is non-negative.
\end{proof}

The argument is the familiar one, written with integrals over actions instead of derivatives of the allocation: it needs neither differentiability of $\alpha$ nor concavity of $U(\cdot,\theta)$, and it uses only the ordinal Spence--Mirrlees condition. If, in addition, the increments $u(a',\cdot)-u(a,\cdot)$, $a<a'$, satisfy WSC and are non-zero on a set of positive measure, then by Proposition~\ref{prop:monsel}, applied with the action set $\alpha(\Theta)$, every incentive compatible allocation is non-decreasing. Among continuous allocations that satisfy the first-order condition, incentive compatibility is then equivalent to monotonicity, under the likelihood ratio condition alone.

The payoff of Example~\ref{ex:posterior}, read as a screening problem with type $\theta=y$, illustrates the gap. Marginal utility $u_a(a,x)=x-1-a$ crosses once in $x$ for every $a$, and the likelihood ratios are strictly increasing, so Propositions~\ref{prop:sm}(a) and \ref{prop:ic} apply. But $U_{a\theta}(a,\theta)=3\theta^2\,\mathrm{Var}(X|\theta)$ vanishes at $\theta=0$ for every $a$, so the strict cardinal Spence--Mirrlees condition fails there, as Proposition~\ref{prop:sm}(b) predicts, since the score $3x\theta^2$, normalized, is constant in $x$ at $\theta=0$.

\section{Monotone equilibria in Bayesian games}\label{sec:games}

Two players, $i$ and $j$, privately observe types $t_i\in T_i$ and $t_j\in T_j$, where $T_i$ is an open interval and $T_j$ an interval. Player $i$'s belief about $t_j$ has a conditional density $p_i(t_j|t_i)$, continuous and positive on $T_j\times T_i$. Player $i$ chooses $a_i$ from $\mathcal A_i\subseteq\R$, and receives $u_i(a_i,a_j)$, measurable and bounded in $a_j$ for each $a_i$; types affect payoffs only through beliefs. Given a strategy $\sigma_j:T_j\to\mathcal A_j$, measurable, player $i$'s expected payoff is
\[
U_i(a_i,t_i;\sigma_j)=\int_{T_j}u_i\big(a_i,\sigma_j(t_j)\big)\,p_i(t_j|t_i)\,dt_j .
\]
The payoff has \emph{single-crossing complementarity} if, for all $a<a'$ in $\mathcal A_i$, the function $a_j\mapsto u_i(a',a_j)-u_i(a,a_j)$ satisfies WSC. If $\sigma_j$ is non-decreasing, the increment $t_j\mapsto u_i(a',\sigma_j(t_j))-u_i(a,\sigma_j(t_j))$ then satisfies WSC as well: if it is positive at $t_j$, then for $t_j'>t_j$ we have $\sigma_j(t_j')\ge\sigma_j(t_j)$, and WSC in $a_j$ gives a non-negative value at $t_j'$. \citet{Athey2001} shows that pure-strategy equilibria in non-decreasing strategies exist under a single crossing condition: whenever opponents use non-decreasing strategies, a player's best response is non-decreasing. The next result derives that condition from the information structure, in the strong form in which every best response, not only some, is non-decreasing.

\begin{proposition}[Monotone best responses]\label{prop:mbr}
The following are equivalent:
\begin{enumerate}
\item[(i)] for every $t_i<t_i'$ in $T_i$, the likelihood ratio $p_i(\cdot|t_i')/p_i(\cdot|t_i)$ is strictly increasing on $T_j$;
\item[(ii)] for every action set $\mathcal A_i$, every payoff $u_i$ and every non-decreasing $\sigma_j$ such that, for all $a<a'$ in $\mathcal A_i$, the increment $t_j\mapsto u_i(a',\sigma_j(t_j))-u_i(a,\sigma_j(t_j))$ satisfies WSC and is non-zero on a set of positive measure, every selection from player $i$'s best-response correspondence to $\sigma_j$ is non-decreasing in $t_i$.
\end{enumerate}
\end{proposition}

\begin{proof}
(i)$\Rightarrow$(ii) is Proposition~\ref{prop:monsel}, with state $x=t_j$, signal $y=t_i$, density $p=p_i$ and payoff $u(a,x)=u_i(a,\sigma_j(x))$, whose increments satisfy the hypotheses of that proposition. (ii)$\Rightarrow$(i): if (i) fails, the proof of Proposition~\ref{prop:monsel}, (ii)$\Rightarrow$(i), gives a bounded $f\in\W$ on $T_j$ and a binary decision problem in which some selection is decreasing. Take $\mathcal A_j=T_j$, $\sigma_j$ the identity, $\mathcal A_i=\{0,1\}$, $u_i(0,a_j)=0$ and $u_i(1,a_j)=f(a_j)$; the increment is $f$, which satisfies WSC and is non-zero on a set of positive measure, and the best-response correspondence of player $i$ coincides with that decision problem.
\end{proof}

Under the hypotheses of (ii) with weak inequalities, log-supermodularity of the beliefs yields the single crossing condition of \citet{Athey2001}, and hence, when action sets are finite and the type distribution satisfies her regularity conditions, an equilibrium in non-decreasing strategies. Condition (i) adds that, against a non-decreasing strategy, no best response of player $i$ fails to be non-decreasing.

The distinction between likelihood ratios and scores appears in the best-response map. Let $\mathcal A_i=\mathcal A_j=\{0,1\}$ and write $\Delta_{a_j}=u_i(1,a_j)-u_i(0,a_j)$. Assume $\Delta_0<0<\Delta_1$, a coordination game, so that single-crossing complementarity holds. Let $T_j$ be compact, and suppose player $j$ uses the cutoff strategy that plays $1$ exactly when $t_j>k$, for $k$ in the interior of $T_j$. Then $U_i(1,t_i)-U_i(0,t_i)=H(t_i,k)$, where
\[
H(t,k)=\Delta_1-(\Delta_1-\Delta_0)\,P_i(t_j\le k\,|\,t),\qquad P_i(t_j\le k\,|\,t)=\int_{\inf T_j}^{k}p_i(s|t)\,ds .
\]

\begin{proposition}[Cutoff best responses]\label{prop:cutoff}
Assume condition (i) of Proposition~\ref{prop:mbr}.
\begin{enumerate}
\item[(a)] For each interior $k$, $H(\cdot,k)$ satisfies SSC on $T_i$. Hence player $i$'s best response to the cutoff $k$ is a cutoff strategy: there is at most one type $b(k)$ with $H(b(k),k)=0$, action $1$ is strictly preferred above it and action $0$ below it.
\item[(b)] Suppose, in addition, that $p_i$ is differentiable in $t_i$ with $\partial_{t_i}p_i$ continuous on $T_j\times T_i$, and that $b(k)\in T_i$. Then $\partial_tH(b(k),k)\ge0$. If the score $\partial_{t_i}\log p_i(\cdot|t_i)$ is strictly increasing at $t_i=b(k)$, then $\partial_tH(b(k),k)>0$, $b$ is differentiable at $k$, and
\[
b'(k)=\frac{(\Delta_1-\Delta_0)\,p_i\big(k\,|\,b(k)\big)}{\partial_tH(b(k),k)}>0 .
\]
\item[(c)] Under the hypotheses of (b), if $\partial_tH(b(k),k)=0$, then $b$ is not differentiable at $k$.
\end{enumerate}
\end{proposition}

\begin{proof}
(a) The increment is $f=\Delta_0\mathbf 1_{\{t_j\le k\}}+\Delta_1\mathbf 1_{\{t_j>k\}}$, which is bounded, satisfies WSC, and takes both signs on sets of positive measure, since $k$ is interior. Theorem~\ref{thm:A} gives SSC of $H(\cdot,k)=\int f\,p_i(\cdot|t)$, and Theorem~\ref{thm:index} gives at most one zero, with $H<0$ to its left and $H>0$ to its right.

(b) Since $T_j$ is compact and $\partial_tp_i$ is continuous, $H$ is continuously differentiable in $(t,k)$, with $\partial_kH(t,k)=-(\Delta_1-\Delta_0)\,p_i(k|t)<0$ and $\partial_tH(t,k)=\int f\,\partial_tp_i(\cdot|t)$. At $t=b(k)$, $H=0$, so $\partial_tH\ge0$ by Corollary~\ref{cor:weak}, and $\partial_tH>0$ under the score condition by Theorem~\ref{thm:B}. The implicit function theorem then gives differentiability of $b$ at $k$ and the formula, with $b'(k)=-\partial_kH/\partial_tH$.

(c) Suppose $b$ is differentiable at $k$. Since $H(b(k'),k')=0$ for $k'$ near $k$ (the zero persists by continuity of $H$ and the sign pattern in (a)), and $H$ is continuously differentiable, a first-order expansion gives $\partial_tH\cdot b'(k)+\partial_kH=0$. With $\partial_tH=0$ this forces $\partial_kH=0$, contradicting $\partial_kH<0$.
\end{proof}

\begin{example}\label{ex:cutoff}
Let $T_j=[0,2]$, $T_i=(-1,1)$, and $p_i(t_j|t_i)=e^{t_jt_i^3}/N(t_i)$, the density of Example~\ref{ex:posterior}. Its likelihood ratios are strictly increasing, so Proposition~\ref{prop:cutoff}(a) applies. Let $c=\Delta_1/(\Delta_1-\Delta_0)\in(0,1)$ and $k_0=2c$. At $t_i=0$, $t_j$ is uniform on $[0,2]$, so $P_i(t_j\le k_0|0)=c$ and $H(0,k_0)=0$: $b(k_0)=0$. But $\partial_tP_i(t_j\le k_0|t)=3t^2\,\mathrm{Cov}_t\big(\mathbf 1_{\{t_j\le k_0\}},t_j\big)$ vanishes at $t=0$, so $\partial_tH(0,k_0)=0$, and by part (c) the best-response cutoff $b$ is not differentiable at $k_0$.
\end{example}

The best-response cutoff is thus well defined and monotone under likelihood ratios alone, which is what existence of a monotone equilibrium needs. Arguments that bound its slope, as in contraction arguments for uniqueness of threshold equilibria, need the score: in Example~\ref{ex:cutoff} the cutoff map is strictly increasing but not differentiable at $k_0$. Iterated elimination of dominated strategies, the route to threshold equilibria in global games \citep{CarlssonvanDamme1993,MorrisShin1998}, rests on the monotonicity of best-response cutoffs, which likelihood ratios deliver; arguments through the slope of the cutoff map, and comparative statics of the equilibrium cutoff, require the score.

\section{Concluding remarks}

Likelihood ratios and scores carry different information: the first is ordinal and governs the global sign pattern of integrals, the second is cardinal and governs their derivatives at a crossing. In decision problems, screening and Bayesian games, likelihood ratios are exactly what monotonicity requires, and the score is exactly what the corresponding derivative conclusions require. Three questions remain open. The first is how exceptional failures of transversality are under strictly increasing likelihood ratios, for instance whether, for generic differentiable kernels, they are confined to a small set of parameters. The second concerns the intermediate case between Proposition~\ref{prop:ordinal}, under which a failure of transversality created by the parametrization is removable, and Proposition~\ref{prop:intrinsic}, under which a failure survives every differentiable reparametrization: when a kernel fails transversality at several parameters, characterize which of those failures can be removed simultaneously by a single reparametrization that preserves differentiability. The third is to extend the index formulation to multidimensional, partially ordered parameters through degree theory.

\end{document}